\documentclass[aip,apl,reprint,longbibliography]{revtex4-1}
\usepackage{graphicx}
\usepackage{multirow}
\draft 

\begin{document}


\title{Frequency-referenced small-angle generator with sub-nanoradian resolution} 



\author{Qiuning Qian}
\thanks{These authors contributed equally to this work.}
\affiliation{Institute of Quantum Information and Technology, School of Communications and Information Engineering, Nanjing University of Posts and Telecommunications, Nanjing 210003, China}

\author{Haoran Zhong}
\thanks{These authors contributed equally to this work.}
\affiliation{Institute of Quantum Information and Technology, School of Communications and Information Engineering, Nanjing University of Posts and Telecommunications, Nanjing 210003, China}

\author{Qiaohui Yang}
\affiliation{State Key Laboratory of Photonics and Communications, Institute of Quantum Electronics, School of Electronics, Peking University, Beijing 100871, China}

\author{Pengyuan Chang}
\email{pychang@njupt.edu.cn}
\affiliation{Institute of Quantum Information and Technology, School of Communications and Information Engineering, Nanjing University of Posts and Telecommunications, Nanjing 210003, China}

\author{Duo Pan}
\email{panduo@pku.edu.cn}
\affiliation{State Key Laboratory of Photonics and Communications, Institute of Quantum Electronics, School of Electronics, Peking University, Beijing 100871, China}

\author{Jingbiao Chen}
\affiliation{State Key Laboratory of Photonics and Communications, Institute of Quantum Electronics, School of Electronics, Peking University, Beijing 100871, China}
\affiliation{Hefei National Laboratory, Hefei 230088, China}


\date{\today}

\begin{abstract}
High-resolution angle generation is essential for scientific and industrial applications. Conventional angle-generation methods are limited by sensor performance and actuator accuracy, making it difficult to achieve sub-nanoradian-level resolution. Here, we demonstrate a frequency-referenced angle generator with ultra-high resolution. An interference filter and a corner-cube array (CCA) are employed to convert minute angular displacements into frequency shifts. The angle-sensing laser is phase-locked to a reference laser whose frequency is stabilized to the $^{87}$Rb cycling transition. The resulting phase error is fed back to a home-made rotary stage for closed-loop frequency-controlled angle generation. 
Theoretical analysis and measured beat-note fluctuations suggest a noise-limited angular resolution of several hundred picoradians, estimated using the calibrated
angular tuning rate. Preliminary experimental results demonstrate clearly resolvable beat-note frequency steps of 80 kHz, corresponding to an equivalent angular increment of approximately 825 prad. Furthermore, angular steps of approximately 825 nrad were independently observed using an autocollimator for a beat-note frequency step of 80 MHz. Such performance holds promise for applications in precision metrology, advanced manufacturing, and large-scale scientific facilities.
\end{abstract}


\maketitle 

High-precision small-angle generation plays a fundamental role in precision metrology, advanced manufacturing, and frontier scientific research. As angular metrology advances into the nanoradian or even picoradian regime~\cite{pisani2020sensor,zheng2023high,li2022position,cao2024accurate,zhai2024high}, systematic errors increasingly dominate the uncertainty budget. To ensure the reliability of angular measurement devices, their calibration must be performed using ultra-high-resolution devices traceable to the SI definition of the radian~\cite{kim2013calibration}. In addition, the development of large-scale scientific facilities and cutting-edge equipment—such as synchrotron radiation facilities~\cite{siewert2014characterization}, X-ray free-electron lasers~\cite{huang2021features}, next-generation extreme ultraviolet (EUV) lithography machines~\cite{jiang2023lithography,pimpin2012review}, beam steering mechanisms~\cite{stoupin2010nanoradian}—imposes unprecedentedly stringent requirements on the control accuracy and resolution of angular displacement.

Currently, mainstream methods for minute-angle generation and calibration mainly rely on closed-loop feedback control based on high-precision sensors and precision mechanical mechanisms, such as sine/tangent bars~\cite{yandayan2012high}, precision rotary stages~\cite{alcock2015novel}, and piezo-driven flexure hinges~\cite{wu2018survey,tan2017two}. Sine/tangent-bar-based methods generate angular displacement by converting linear displacement into rotation angle through geometric relationships. Combined with capacitive sensors, these systems can achieve angular steps at the level of $10^{-3}$ arcsec~\cite{yandayan2012high}. Precision rotary-stages, especially air-bearing rotation stages, provide smooth motion over an exceptionally wide measurement range. However, constrained by the physical step size of the driving mechanisms and the electronic subdivision limits of the angle encoders, these systems achieve an angular resolution of only 0.005 arcsec to 0.01 arcsec~\cite{heikkinen2017interferometric,just2003calibration}. Flexure-hinge mechanisms provide backlash-free and frictionless motion with high stiffness and repeatability, making them particularly suitable for ultra-small angular positioning. Most recently, a piezo-actuated cartwheel-flexure nano-angle generator with a high-resolution angle encoder achieves a clear step size of 500 picoradians under open-loop operation~\cite{alcock2015novel,alcock2022generating}. 
Despite these advancements, the achievable angular resolution is fundamentally limited by the performance of the sensing and feedback chain. Electronic subdivision and interpolation are highly susceptible to environmental disturbances and electrical noise, while interpolation further introduces additional uncertainty. Consequently, achieving sub-nanoradian-level angular generation and control remains challenging.

Frequency is considered one of the most accurately measurable physical quantities. As Arthur Schawlow, the 1981 Nobel Laureate in Physics, stated: ``Never measure anything but frequency"\cite{hansch2006nobel}. Our previous work introduced a quantum frequency-based method, in which angular displacement is converted into frequency shifts utilizing the sensitivity of laser frequency to the rotation angle of an interference filter and the cavity length of the resonator~\cite{chang2025quantum,chang2025common,chang2025ultrahigh}. However, a complete closed-loop control system requires not only high-resolution angular measurement but also angular generation and calibration. 

In this Letter, we demonstrate a frequency-referenced angle generator, in which angle increments are directly controlled by frequency using the phase-locking technique. The angular displacement can be characterized by the frequency shifts of the angle-sensing laser. The rotation angle is controlled by phase-locking the
angle-sensing laser (slave laser) to a reference laser (master laser) stabilized to the $^{87}$Rb cycling transition using modulation transfer spectroscopy (MTS)\cite{Miao2022,Lee2023,Doringshoff2019}. The beat note between the angle-sensing laser and the master laser is compared with an external reference signal using a phase–frequency detector (PFD), generating an error signal that is fed back to the piezoelectric
actuator (PZT) to achieve precise angular generation. This frequency-referenced approach offers a promising route toward sub-nanoradian-resolution angle generation through closed-loop control.

\begin{widetext}

\begin{figure}[htbp]
	\centering
	\includegraphics[width=\columnwidth]{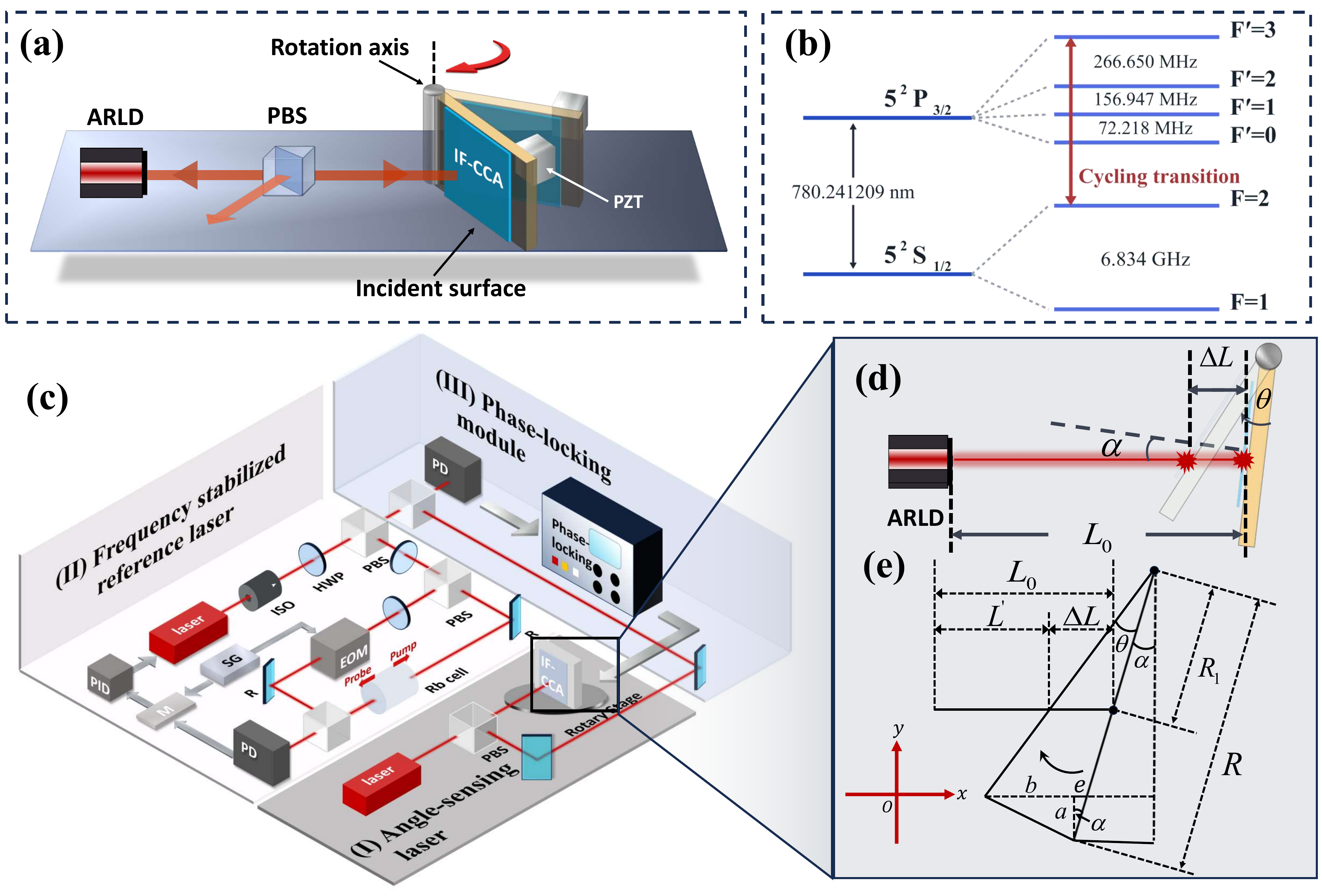}
	\caption{(a) Schematic of the angle-sensing laser. (b) Hyperfine energy-level structure of the $^{87}\mathrm{Rb}$ $D_2$ transition.  (c) Schematic of the frequency-referenced angle generator. ISO, isolator; HWP, half-wave plate; PBS, polarizing beam splitter; M, mixer; R, reflective mirror; PD, photodetector; SG, signal generator; PID, proportional–integral–derivative controller; Rb cell, rubidium vapor cell; EOM, electro-optical modulator. (d) Schematic of the cavity-length variation during rotation. ARLD, anti-reflection laser diode; $L_0$, initial cavity length; $\Delta L$, the change of the cavity length.
	(e) Geometrical model of the cavity-length variation.
	$R$, the length of the rotation arm; $R_1$, the distance from the rotation axis to the laser incidence point; $a$ and $b$, the displacements of the rotation-arm
	endpoint along the $y$ and $x$ directions, respectively; $e$, the distance along the laser propagation ($x$) direction between the projection of the rotated arm endpoint onto the initial arm and the initial arm endpoint.}
	\label{fig1}
\end{figure}
\end{widetext}

When the initial angle between the normal line of the interference filter (IF) and the laser propagation direction is $\alpha$, the transmission frequency shifts with the rotation of the IF and is expressed as~\cite{baillard2006interference,thompson2012narrow,gilowski2007narrow}

\begin{equation}
	f_{\mathrm{IF}} = \frac{c}{{\lambda_0} \sqrt{1 - \frac{\sin^2 (\alpha + \theta)}{n_{\mathrm{eff}}^2}}},
	\label{eq:1}
\end{equation}

where $\lambda_0$ is the wavelength of the transmitted light at normal incidence, $c$ is the speed of light, $n_{\mathrm{eff}}$ is the effective refractive index of the IF, and $\theta$ is the rotation angle (defined as positive in the clockwise direction).

As shown in Fig.~\ref{fig1}(a), the IF is rigidly attached to the rear surface of a corner cube array (CCA).  As the IF--CCA rotates, both the effective cavity length and the incidence angle on the IF vary simultaneously, resulting in corresponding shifts of the cavity-mode frequency and the IF transmission frequency.

As illustrated in Fig.~\ref{fig1}(e), $L_0$ is the initial cavity length and $R_1$ denotes the distance between the laser incidence point on the corner cube and the rotation axis. When rotating by an angle $\theta$, the incidence angle on the IF changes from $\alpha$ to $\alpha+\theta$. Based on the geometrical relationship of the rotating IF--CCA, the corresponding cavity-length variation can be expressed as
\begin{widetext}
\begin{equation}
	\Delta L=
	\frac{
		R_1\left[
		\sin(\alpha+\theta)
		-\cos(\alpha+\theta)\tan\alpha
		\right]
	}{
		1-
		\sqrt{
			\left[\cos\alpha-\cos(\alpha+\theta)\right]^2
			+
			\left[\sin\alpha-\cos(\alpha+\theta)\tan\alpha\right]^2
		}
	}.
	\label{eq:2}
\end{equation}
\end{widetext}
 Given that a cavity-length change of $\lambda/2$ corresponds to a cavity-mode frequency shift of $c / 2 L$, we obtain
 \begin{equation}
 	\Delta f
 	=
 	\frac{c}{\lambda_{\alpha}L_0}\Delta L.
 	\label{eq:3}
 \end{equation}
 Here, the cavity-mode frequency is used as the angle-sensing frequency.
 At the initial angle of incidence $\alpha$, the transmission wavelength selected by the IF is
 $\lambda_{\alpha}=\lambda_0\sqrt{1-\sin^2\alpha/n_{\mathrm{eff}}^2}$.
 Denoting the corresponding initial frequency by $f_{\alpha}$, the angle-sensing frequency after a cavity-length variation $\Delta L$ is then given by
 \begin{equation}
 	f=f_{\alpha}+
 	\frac{c\Delta L}
 	{\lambda_{\alpha}L_0}.
 	\label{eq:4}
 \end{equation}
Given that the laser frequency is on the order of $10^{14}~\mathrm{Hz}$, the rotation angle of the IF can be determined via heterodyne detection. When the frequency of the reference laser is $f_\mathrm{r}$, the beat note between them is
\begin{equation}
	f_\mathrm{b} = f_{\alpha}+
	\frac{c\Delta L}
	{\lambda_{\alpha}L_0} - f_\mathrm{r}.
	\label{eq:5}
\end{equation}
The beat note \(f_b\) is divided by a frequency division factor \(N\) and then compared with the signal-generator frequency \(f_s\). The residual frequency error can therefore be written as
\begin{equation}
	\delta = f_\mathrm{s} - \frac{f_\mathrm{b}}{N} .
	\label{eq:6}
\end{equation}
By regulating the frequency difference $\delta$ to zero, we obtain
\begin{equation}
	f_\mathrm{s} = \frac{1}{N} \left[ f_{\alpha}+
	\frac{c\Delta L}
	{\lambda_{\alpha}L_0} - f_\mathrm{r} \right].
	\label{eq:7}
\end{equation}

Defining the frequency--angle mapping in Eq.~(\ref{eq:7}) as $f_s=F(\theta)$, the rotation angle can be determined from its inverse function,
\begin{equation}
	\theta=F^{-1}(f_s).
	\label{eq:8}
\end{equation}
Thus, the angular displacement can be directly determined from the control input frequency $f_s$.

As shown in Fig.~\ref{fig1}(c), the prototype design consists of the angle-sensing laser(I), the frequency-stabilized master laser(II) and the phase-locking module(III). Fig.~\ref{fig1}(a) shows the schematic of the angle-sensing laser. The CCA can retroreflect obliquely incident light back toward its source, forming a self-aligned resonator that provides high alignment tolerance and maintains stable laser oscillation over a range of incident angles~\cite{chang2025adjustment,wang2024single}. The IF is rigidly attached to the rear surface of the CCA, and both components are mounted together on a support structure. A piezoelectric actuator (PZT) is attached to the back of the support structure to drive the rotation. The rotation of the IF--CCA assembly shifts the transmission frequency and cavity-mode frequency, enabling high-resolution angle-sensing.  A polarization beam splitter (PBS) divides the laser beam into two components. One beam is transmitted and reflected back by the CCA into the cavity to maintain laser oscillation, while the other is output as the angle-sensing laser (slave laser) and is subsequently heterodyned with the reference laser (master laser). 

The reference laser (master laser) is stabilized to the $^{87}$Rb atomic transition using modulation transfer spectroscopy (MTS). The reference-laser beam passes through an optical isolator (ISO) and is split by a half-wave plate (HWP) and a polarization beam splitter (PBS). The transmitted beam serves as the output, whereas the reflected beam is directed to the MTS system for frequency stabilization. The reflected beam is then further divided into pump and probe beams. The pump beam is phase-modulated by an electro-optic modulator (EOM) driven by a signal generator (SG), whereas the probe beam counter-propagates through the Rb vapor cell. The probe beam is detected by a photodetector (PD), amplified, and demodulated to obtain a dispersion-like MTS error signal. This error signal is then processed by a proportional-integral-derivative (PID) controller and fed back to the reference laser for frequency stabilization. The phase-locking module~\cite{santarelli1994heterodyne,bordonalli1999high} is applied to lock the angle-sensing laser to the frequency-stabilized master laser. The SG provides a  reference signal, whose frequency serves as the control input for the angle generator. The beat note is detected, amplified, and compared with the reference signal, generating an error signal that is fed back to the PZT for closed-loop angle generation.
\begin{figure}[htbp]
	\centering
	\includegraphics[width=\linewidth]{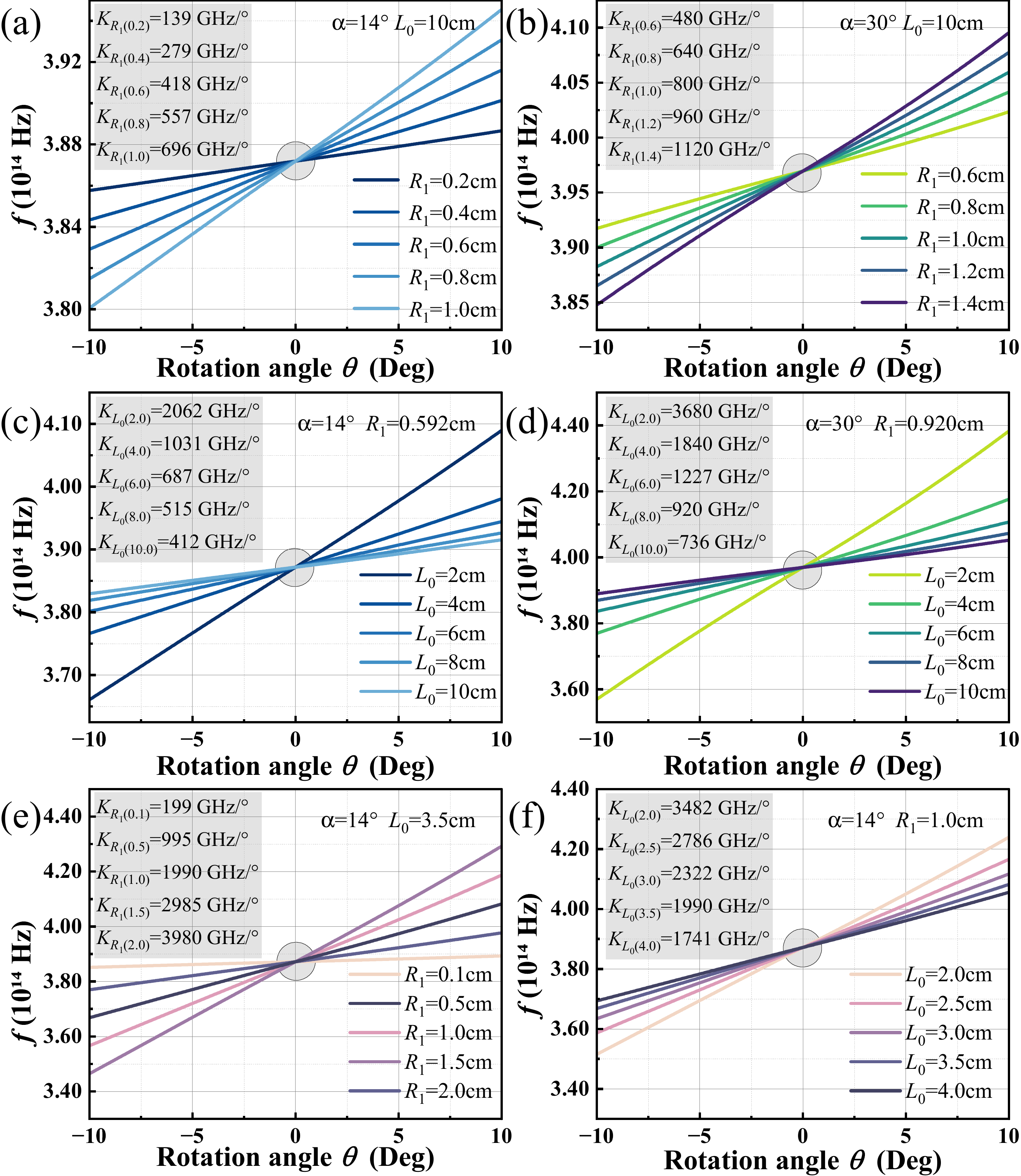}
	\caption{Cavity-mode frequency as a function of the rotation angle for different $R_1$ and $L_0$, with the corresponding angular tuning rates $K$ indicated. (a) (b) Variation with $R_1$ at initial angles of $14^\circ$ and $30^\circ$, respectively, with $L_0=10$~cm.
	(c)(d) Variation with $L_0$ at initial angles of $14^\circ$ and $30^\circ$, respectively, with $R_1=0.592$~cm and $0.920$~cm.
	(e) Variation with $R_1$ at $\alpha=14^\circ$ and $L_0=3.5$~cm.
	(f) Variation with $L_0$ at $\alpha=14^\circ$ and $R_1=1$~cm.}
	\label{fig2}
\end{figure}

The cavity-mode frequency is plotted as a function of the rotation angle for different values of $R_1$ and $L_0$ in Fig.~\ref{fig2}. To quantitatively characterize the variation of the angle-sensing laser frequency with respect to the rotation angle $\theta$, we define the angular tuning rate $K$, which represents the changing rate of the laser frequency. Taking the derivative of Eq.~(\ref{eq:4}) at $\theta = 0^{\circ}$ generates the angular tuning rate $(\mathrm{Hz}/^\circ)$
\begin{equation}
	K=\left.\frac{\mathrm{d}f}{\mathrm{d}\theta}\right|_{\theta=0}
	\frac{\pi}{180}
	=\frac{cR_1}{\lambda_\alpha L_0}
	\sec(\alpha)\frac{\pi}{180}.
	\label{eq:9}
\end{equation}
The residual frequency fluctuations of the phase-locked
beat note limit the minimum distinguishable frequency step. Here, $\sigma_{f_b}$ denotes the standard deviation of the
beat-note frequency from its mean value. Following the two-standard-deviation
criterion used to characterize resolution in optical
sensing~\cite{Ushakov2014,Li2023}, we estimate the
noise-limited angular resolution $\psi$ (rad) as
\begin{equation}
	\psi = \frac{2\sigma_{f_b}}{K}\frac{\pi}{180}.
	\label{eq:14}
\end{equation}
In Fig.~\ref{fig2}(a), for an initial angle of $14^\circ$ and an initial cavity length of 10~cm, increasing $R_1$ from 0.2 to 1.0~cm raises the angular tuning rate $K$ from 139 to 696~GHz/$^\circ$, resulting in higher angular resolution.
This trend is also evident in Fig.~\ref{fig2}(b), where $K$ increases from 480 to 1120~GHz/$^\circ$ as $R_1$ increases from 0.6 to 1.4~cm at an initial angle of $30^\circ$. For the same $R_1$, the tuning rates at $30^\circ$ are consistently higher than those at $14^\circ$, showing that the initial angle also plays a significant role in determining angular resolution.
In Fig.~\ref{fig2}(c) and (d), with $R_1=0.592$~cm at an initial angle of $14^\circ$ and $R_1=0.920$~cm at $30^\circ$, respectively, increasing $L_0$ from 2 to 10~cm reduces $K$ from 2062 to 412~GHz/$^\circ$ and from 3680 to 736~GHz/$^\circ$. This trend indicates that reducing the initial cavity length increases the angular tuning rate, which in turn improves the angular resolution.
Fig.~\ref{fig2}(e) and (f) focus on narrower parameter ranges, with $R_1$ varied from 0.1 to 2.0~cm and $L_0$ from 2.0 to 4.0~cm, respectively. 

A larger angular tuning rate $K$ can be achieved by reducing $L_0$ or increasing $R_1$. 
However, mode-hop-free operation during rotation also requires that the difference between the cavity-mode frequency and the IF transmission frequency not exceed half the cavity-mode spacing~\cite{Guo2018ModeHop}. 
An excessively large $K$ may increase the mismatch between the cavity-mode frequency shift and the IF transmission frequency shift, thereby limiting the mode-hop-free tuning range. Conversely, increasing $L_0$ can improve their frequency matching at the expense of angular resolution. 
Considering this trade-off and the need for a
compact and integrated system, we selected $L_0=3.5$~cm and $R_1=1.0$~cm for the preliminary experiment, corresponding to a nominal angular tuning rate of $1990$~GHz/$^\circ$. 
Assuming that the cavity-mode frequency coincides with the IF transmission frequency at $\theta=0$, the half-free-spectral-range criterion, $|f_{\mathrm{cav}}-f_{\mathrm{IF}}|\leq c/(4L_0)$, yields an estimated mode-hop-free cavity-mode frequency interval of $387.189671$–$387.195040$~THz, with a total tuning span of approximately $5.369$~GHz. Using the nominal angular tuning rate, this frequency interval corresponds to an angular range of approximately $\pm23.54$~$\mu\mathrm{rad}$.

Fig.~\ref{fig3}(a) shows a photograph of the preliminary experimental setup and Fig.~\ref{fig3}(b) provides an enlarged view of the angle-sensing laser. At an initial angle of $\alpha=14^\circ$, the experiment includes three parts: evaluation of the frequency stability of the master laser, angular resolution verification, and calibration of the angle generator.  

\begin{widetext}
	
\begin{figure}[htbp]
	\centering
	\includegraphics[width=\columnwidth]{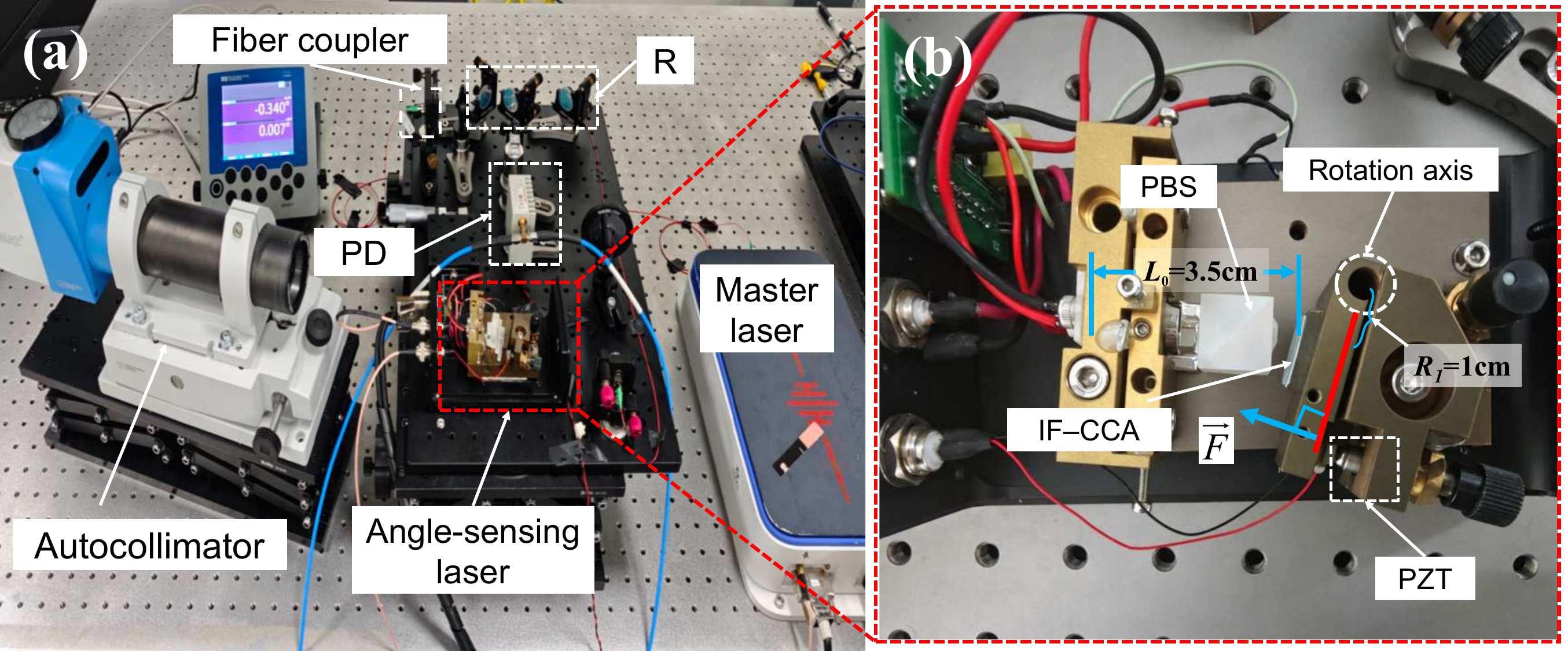}
	\caption{\label{fig3} (a) Photograph of the experimental setup, including the angle-sensing laser, frequency-stabilized master laser, and autocollimator. (b) Enlarged view of the  angle-sensing laser, including the IF--CCA assembly, PBS, rotation axis, and PZT.}
\end{figure}

\begin{figure}[htbp]
	\centering
	\includegraphics[width=\columnwidth]{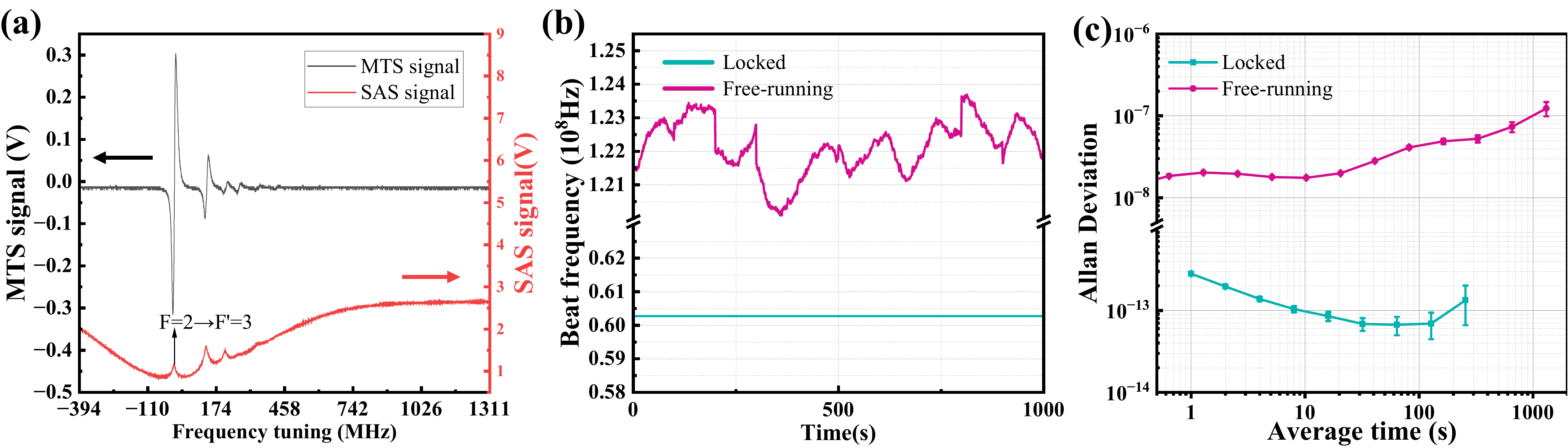}
	\caption{\label{fig4} (a) SAS spectrum of the Rb atomic transition (red line) and MTS error signal of the master laser (black line). (b) Frequency difference between two identical and independent master lasers as a function of time under free-running and locked conditions. (c) Allan deviation of the beat-note frequency as a function of averaging time before and after locking.}
\end{figure}

\end{widetext}

 Fig.~\ref{fig4}(a) illustrates the saturated absorption spectroscopy (SAS) spectrum of $^{87}$Rb and the corresponding MTS error signal. The marked $F=2\rightarrow F'=3$ cycling line was selected as the frequency reference, with the zero crossing of the MTS signal serving as the locking point. The stabilization performance was evaluated from the beat note between two identical and independent master lasers, with one laser frequency shifted to generate a measurable frequency difference.  Fig.~\ref{fig4}(b) shows that the beat-frequency fluctuations are significantly suppressed after locking compared with the free-running condition. The corresponding Allan deviations are shown in Fig.~\ref{fig4}(c). The Allan deviation after locking reaches $2.8\times10^{-13}$ at 1~s, confirming adequate short-term frequency stability for angle generation.

\begin{widetext}

\begin{figure}[htbp]
	\centering
	\includegraphics[width=\columnwidth]{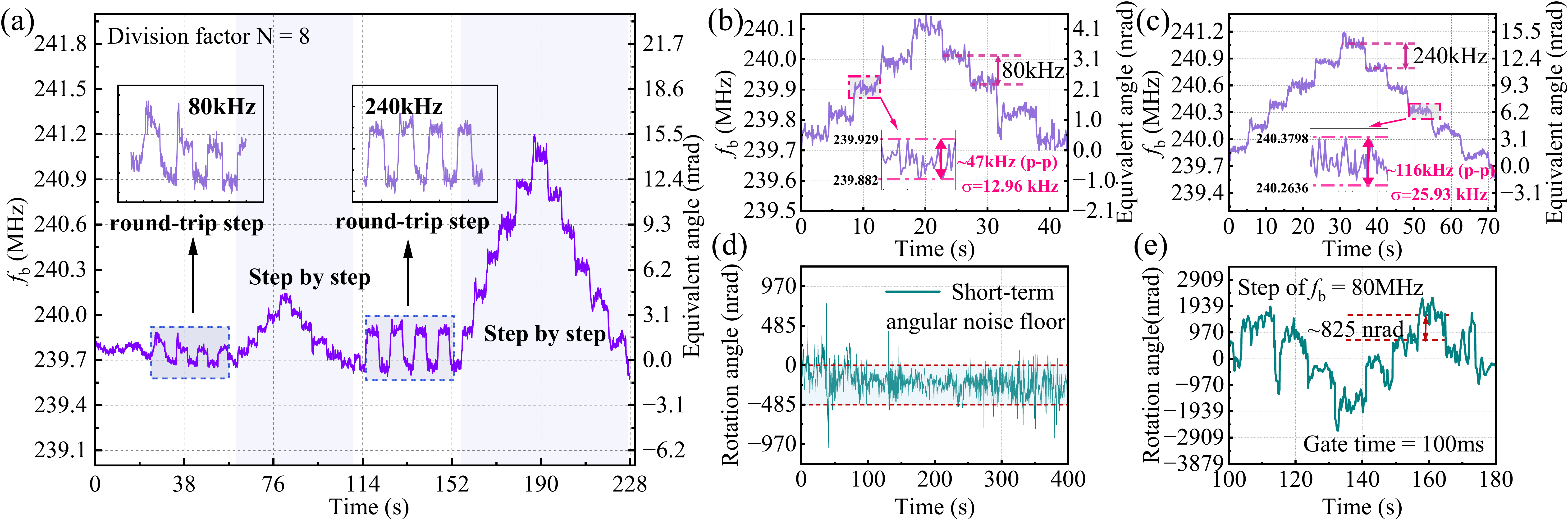}
	\caption{\label{fig5} (a) Beat-note frequency measured by the photodetector during stepwise variation of the control-input frequency. (b) Successive increase and decrease of the beat-note frequency with an 80~kHz step. (c) Successive increase and decrease of the beat-note frequency with a 240~kHz step. (d) Background angular fluctuation over 400~s. (e) Angular displacement corresponding to a beat-note frequency step of 80~MHz. The right vertical axes in (b) and (c) show the equivalent angles calculated from the beat-note frequencies using the calibrated angular tuning rate. }
\end{figure}

\end{widetext}

To evaluate the system's ability to resolve small
angular increments, the beat-note frequency \(f_\mathrm{b}\) was measured under round-trip and bidirectional stepwise variations of the control-input frequency, as shown in Fig.~\ref{fig5}(a). Figs.~\ref{fig5}(b) and (c) show the results for control-input frequency steps of 10~kHz and 30~kHz, respectively. With a frequency division factor of $N=8$, the corresponding
beat-note frequency steps of 80~kHz and 240~kHz are clearly
resolved. The peak-to-peak beat-note frequency fluctuations
are approximately 47~kHz and 116~kHz, respectively,
with corresponding standard deviations of 12.96~kHz
and 25.93~kHz.
Using the theoretical angular tuning rate of
$K=1990~\mathrm{GHz/^\circ}$ at an initial angle of
$14^\circ$, these frequency steps correspond to theoretical
angular increments of approximately 0.7~nrad and 2.1~nrad,
respectively. The theoretical angular increments at different
initial angles, calculated using the nominal angular
tuning rates, are summarized in Table~\ref{tab:1}.
\begin{table}[htbp]
	\caption{\label{tab:1} Theoretical angular increments corresponding
		to different beat-note frequency steps and initial
		angles, calculated using the nominal angular tuning rates.}
	\begin{ruledtabular}
		\begin{tabular}{ccc}
			Initial angle
			& Step of $f_b$
			& Angular increment \\
			($^\circ$)
			& 
			& (nrad) \\
			\hline
			
			$14^\circ$ & $80~\mathrm{kHz}$    & $0.702$ \\
			& $240~\mathrm{kHz}$   & $2.105$ \\
			& $80~\mathrm{MHz}$ & $701.675$ \\
			
			$30^\circ$ & $80~\mathrm{kHz}$    & $0.611$ \\
			& $240~\mathrm{kHz}$   & $1.833$ \\
			& $80~\mathrm{MHz}$ & $610.869$ \\
			
		\end{tabular}
	\end{ruledtabular}
\end{table}

To calibrate the angle generator, the actual angular 
displacement was measured using a commercial 
autocollimator (ELCOMAT\textsuperscript{\textregistered} 5000), 
with a minimum selectable display resolution of 
0.001~arcsec (4.85~nrad), a reproducibility 
of 0.05~arcsec (242~nrad), and an accuracy 
of $\pm$0.1~arcsec ($\pm$485~nrad) over any 
20~arcsec range and $\pm$0.25~arcsec 
($\pm$1212~nrad) over the total measurement 
range~\cite{MWO_ELCOMAT5000}. A reflective target mirror was mounted parallel to the IF--CCA assembly. Rotation of the assembly changes the direction of the reflected beam, which is detected by the autocollimator to determine the corresponding angular displacement~\cite{Larichev2023,Kinnane2015,Mendenhall2016}. Fig.~\ref{fig5}(d) shows short-term background angular fluctuations of approximately 500~nrad, which may arise from the combined effects of
the intrinsic noise of the autocollimator,
mechanical instability of the supporting platform,
and air refractive-index fluctuations along
the optical path. To make the generated angular displacement distinguishable from this background noise, a larger control-input frequency step of \(10~\mathrm{MHz}\) was applied, corresponding to an \(80~\mathrm{MHz}\) beat-note frequency step. As shown in Fig.~\ref{fig5}(e), the angular displacement was measured with a gate time of \(100~\mathrm{ms}\). 
For a beat-note frequency step of 80~MHz, bidirectional
angular steps of approximately 825~nrad were observed using the autocollimator. The corresponding
theoretical angular step is 702~nrad, calculated
using the nominal angular tuning rate of
$1990~\mathrm{GHz/^\circ}$. Based on the experimentally
observed angular steps, the angular tuning rate was
calibrated to $1692~\mathrm{GHz/^\circ}$. 
The experimentally resolved beat-note frequency
steps of 80~kHz and 240~kHz correspond to angular
increments of approximately 0.825~nrad and
2.476~nrad, respectively, when converted using the
calibrated angular tuning rate. Based on Eq.~(10),
the corresponding noise-limited angular resolutions
are estimated to be 267~prad and 535~prad.

The tolerance analysis based on Eq.~(9) yields a 95\% coverage interval of $[-1.38\%, +1.39\%]$ for the relative deviation of $K$ arising solely from system parameter deviations. This suggests that the observed calibration discrepancy is primarily associated with mechanical disturbances during calibration. In the preliminary experiment, the autocollimator and the angle-sensing laser were mounted on separate platforms without rigid mechanical coupling. Relative angular motion between the two platforms may therefore have affected the calibration of $K$. Future improvements will focus on rigidly mounting the autocollimator and the angle-sensing laser on a common platform, followed by repeated calibrations.

\begin{table*}[t]
	\caption{\label{tab:uncertainty}
		Input deviations and assigned distributions for the Monte Carlo
		uncertainty analysis.}
	\begin{ruledtabular}
		\begin{tabular}{l l c c c}
			Error source
			& Physical origin
			& Distribution
			& Std.\ dev.\ $\sigma$
			& Variance $\sigma^2$ \\
			\hline
			$\delta\alpha$
			& Initial incidence angle calibration error
			& Normal
			& $15~\mathrm{nrad}$
			& $225~(\mathrm{nrad})^2$ \\
			
			$\delta R_1$
			& Positioning of the laser spot relative to the rotation axis
			& Normal
			& $50~\mu\mathrm{m}$
			& $2500~(\mu\mathrm{m})^2$ \\
			
			$\delta L_0$
			& Cavity-length deviations due to assembly and thermal expansion
			& Normal
			& $175~\mu\mathrm{m}$
			& $30\,625~(\mu\mathrm{m})^2$ \\
			
			$\delta n_{\mathrm{eff}}$
			& Effective refractive index of the interference filter
			& Normal
			& $0.002$
			& $4\times10^{-6}$ \\
			
			$\delta n_{\mathrm{air}}$
			& Residual air refractive-index variation
			& Normal
			& $5\times10^{-9}$
			& $2.5\times10^{-17}$ \\
		\end{tabular}
	\end{ruledtabular}
\end{table*}

To evaluate the uncertainty in the rotation angle
inferred from the beat-note frequency, we employed
the Monte Carlo method described in Supplement 1
to the Guide to the Expression of Uncertainty in
Measurement (GUM), JCGM~101 \cite{JCGM101_2008}.
A total of $10^6$ Monte Carlo trials were performed at
each target rotation angle.
The model accounts for five sources of uncertainty
arising from parameter deviations and environmental
disturbances. 
Here, $\delta n_{\mathrm{air}}$ represents the residual
change in the air refractive index between the
zero-angle reference and the subsequent measurement.
All five deviations were modeled as independent,
normally distributed random variables with zero means.
Table~\ref{tab:uncertainty} summarizes their physical
origins and assigned distribution parameters.

The residual air refractive-index variation
$\delta n_{\mathrm{air}}$ was included as a
first-order beat-note frequency shift,
$\Delta f_{\mathrm{air}}\simeq
-f_\alpha\delta n_{\mathrm{air}}/n_{\mathrm{air},0}$,
assuming that the effective cavity optical path
is entirely in air.
The standard deviations of $R_1$ and $L_0$
were each set to 0.5\% of their nominal values,
corresponding to 50~$\mu$m and 175~$\mu$m,
respectively.
These input uncertainties were assumed for
the sensitivity analysis rather than determined
from experimental measurements.

\begin{widetext}

\begin{figure}[htbp]
	\centering
	\includegraphics[width=0.85\columnwidth]{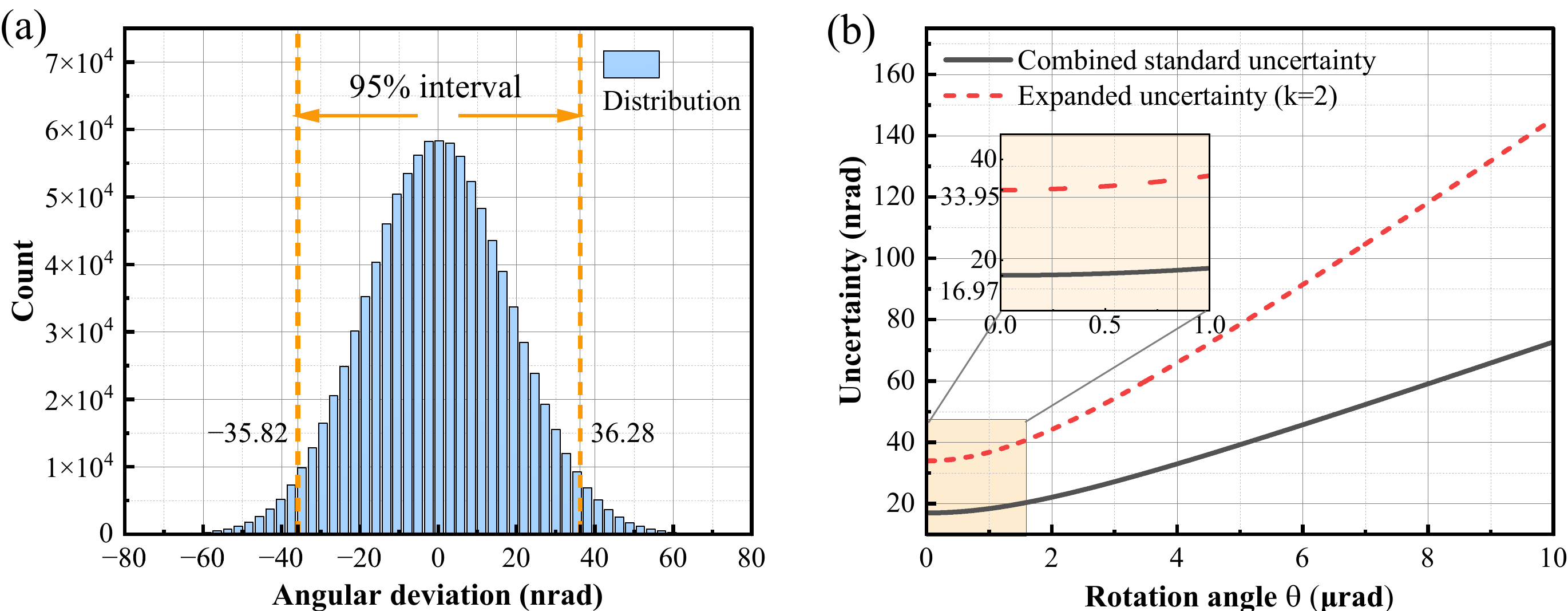}
	\caption{Monte Carlo evaluation of angular uncertainty.
		(a) Histogram of angular deviations at
		$\theta=1~\mu\mathrm{rad}$, obtained from
		$10^6$ Monte Carlo samples; the orange dashed
		lines indicate the central 95\% coverage interval.
		(b) Combined standard uncertainty and expanded
		uncertainty ($k=2$) as functions of the rotation
		angle; the inset shows an enlarged view of the
		0--1~$\mu\mathrm{rad}$ range.}
	\label{Fig.6}
\end{figure}

\end{widetext}

Fig.~\ref{Fig.6} presents the results of
the Monte Carlo uncertainty evaluation.
Fig.~\ref{Fig.6}(a) shows the histogram
of angular deviations at a target rotation angle
of $\theta=1~\mu\mathrm{rad}$, obtained from
$10^6$ Monte Carlo samples. The angular deviations
exhibit a normal distribution,
with a combined standard uncertainty of
18.39~nrad and an expanded uncertainty of
36.78~nrad for a coverage factor of $k=2$.
The central 95\% coverage interval obtained
from the Monte Carlo simulation is
$[-35.82,\,36.28]$~nrad.
Fig.~\ref{Fig.6}(b) shows the combined
standard uncertainty and expanded uncertainty
($k=2$) as functions of the rotation angle
$\theta$. At $\theta=0$, the combined standard
uncertainty is 16.97~nrad, primarily arising
from residual air refractive-index fluctuations.
As shown in the inset, the uncertainty increases
slowly over the range of 0--1~$\mu\mathrm{rad}$,
where the contribution from air refractive-index
fluctuations remains dominant. As $\theta$
increases, the uncertainties associated with
the initial cavity length $L_0$ and the distance
$R_1$ between the laser incidence point and the
rotation axis become dominant, leading to an
approximately linear increase in angular
uncertainty.

In conclusion, we proposed a frequency-referenced
small-angle generator with a designed angular
resolution at the sub-nanoradian level.
Utilizing the sensitivity of laser frequency to the rotation angle of an interference filter and the cavity length of the resonator, minute angular displacements are sensed. The angle-sensing laser is phase-locked to a frequency-stabilized master laser referenced to the $^{87}$Rb cycling transition, enabling direct frequency control of angular increments.
Preliminary experiments demonstrated that beat-note frequency steps corresponding to equivalent angular increments of several hundred picoradians could be clearly resolved, with residual beat-note frequency fluctuations on the order of tens of kilohertz.

Previous studies have shown that the tracking accuracy of the phase-locking technique can reach the 1~Hz level\cite{shi2019realization,oelker2019demonstration,larsson2024zero}. In the present system, the residual beat-note frequency fluctuations are primarily attributed to the limited
dynamic response of the PZT. Reducing the mechanical
load on the PZT through a lightweight design could improve its dynamic response and increase
the achievable closed-loop bandwidth, thereby reducing residual
beat-note frequency fluctuations and improving
angular resolution. The initial cavity length $L_0$ can be appropriately increased to improve the matching between the cavity-mode frequency and the transmission frequency, thereby expanding the mode-hop-free tuning range. Although this comes at the expense of a slight reduction in angular resolution, the proposed method still offers promising high-resolution angle-generation performance. Furthermore, employing an optical frequency comb (OFC) as the master frequency reference~\cite{Liu:23,Deschenes2013,Niu2023,Santic2019} could allow the beat-note frequency
to remain within the photodetector bandwidth over an extended angular range through appropriate
comb-mode selection, thereby expanding the angle-generation range. 

%
%

%

\begin{acknowledgments}
	This work was supported by the National Natural Science Foundation of China 
	(12503075, 12503074); Basic Research Program of Jiangsu (BK20240613); 
	Natural Science Foundation of Nanjing University of Posts and Telecommunications 
	(NY224123); State Key Laboratory of Photonics and Communications (2025QZKF01); 
	Postgraduate Research \& Practice Innovation Program of Jiangsu Province 
	(SJCX25\_0317); Natural Science Research Start-up Foundation of Recruiting 
	Talents of Nanjing University of Posts and Telecommunications (NY222112); 
	Beijing Nova Program (20240484696); Innovation Program for Quantum Science 
	and Technology (2021ZD0303202); and Wenzhou Major Science and Technology 
	Innovation Key Project (ZG2020046).
\end{acknowledgments}

\section*{AUTHOR DECLARATIONS}

\subsection*{Conflict of Interest}
The authors have no conflicts to disclose.

\subsection*{Author Contributions}
Qiuning Qian and Haoran Zhong contributed equally to this work.

\textbf{Qiuning Qian:} Data curation (equal); Formal analysis (equal); Investigation (equal); Methodology (equal); Writing -- original draft (equal); Writing -- review \& editing (equal). \textbf{Haoran Zhong:} Data curation (equal); Investigation (equal); Validation (equal). \textbf{Pengyuan Chang:} Conceptualization (equal); Formal analysis (equal); Funding acquisition (equal); Investigation (equal); Methodology (equal); Validation (equal). \textbf{Duo Pan:} Methodology (equal); Validation (equal); Writing -- review \& editing (equal). \textbf{Qiaohui Yang:} Data curation (equal); Validation (equal). \textbf{Jingbiao Chen:} Conceptualization (equal); Funding acquisition (equal); Project administration (equal); Resources (equal); Supervision (equal).

\section*{DATA AVAILABILITY}
The data that support the findings of this study are available from the corresponding author upon reasonable request.

\bibliography{references}

\end{document}